\documentclass[fleqn,10pt]{wlscirep}
\usepackage[utf8]{inputenc}
\usepackage[normalem]{ulem}
\usepackage[T1]{fontenc}
\usepackage{verbatim}

\usepackage{xcolor}
\colorlet{magenta}{black}
\colorlet{red}{black}

\usepackage{ifthen}
\newif\ifarxiv
\arxivtrue

\newcommand{\fdiciotto}{$^{18}\mathrm{F}${ }}

\title{Towards dose on demand production of $^{18}$F radiopharmaceuticals via high-rep rate laser-driven accelerators and microfluidic systems}
\author[1,*]{Martina Salvadori}
\author[2]{Valentina Arima}
\author[1]{Federica Baffigi}
\author[1]{Fernando Brandi}
\author[3]{Pablo Cirrone}
\author[1]{Lorenzo Fulgentini}
\author[1]{Petra K\"oster}
\author[4]{Daniele Panetta}
\author[5]{Giancarlo Pascali}
\author[3]{Giada Petringa}
\author[2]{Alessandra Zizzari}
\author[1,6]{Leonida A. Gizzi}
\author[1]{Luca Labate}

\affil[1]{Consiglio Nazionale delle Ricerche - Istituto Nazionale di Ottica (CNR-INO), Intense Laser Irradiation Laboratory, Pisa, Italy}
\affil[2]{Consiglio Nazionale delle Ricerche, Istituto di Nanotecnologia (CNR-NANOTEC), Lecce, Italy}
\affil[3]{Istituto Nazionale di Fisica Nucleare - Laboratori Nazionali del Sud (INFN-LNS), Catania, Italy}
\affil[4]{Consiglio Nazionale delle Ricerche - Istituto di Fisiologia Clinica (CNR-IFC), Pisa, Italy}
\affil[5]{University of New South Wales, Sydney, Australia}
\affil[6]{Extreme Light Infrastructure ERIC (ELI-ERIC), Prague, Czech Republic}

\affil[*]{martina.salvadori@ino.cnr.it}

\begin{abstract}
\subsection*{Background}
Positron Emission Tomography (PET) relies on the availability of short-lived, positron emitting radiopharmaceuticals. These are nowadays mainly produced at selected cyclotron facilities, where technological and economic considerations bound to the production of large batches, which are then distributed across nearby hospitals. Over the past decade, novel concept laser-driven proton accelerators have been developed. 
Acceleration of proton beams up to $\sim\!10$s of MeV energy is now routinely performed at medium scale laser facilities, with yields exceeding $10^{10}$ particles per laser shot. Recent advances in high power laser technology are expected to make it possible  reaching repetition rates up to 100Hz in the near future, thus making this technology appealing for widespread radiopharmaceuticals production, by exploting at the same time recent developments in microfluidic technology. 

\subsection*{Methods}
An experimental campaign was carried out to assess the production of \fdiciotto via irradiation, under controlled conditions, of a microfluidic chip filled with  $[^{18}\mathrm{O}]\mathrm{H_2 O}$ using laser-driven proton beams accelerated  at a low laser repetition rate.
A Montecarlo numerical code was developed on purpose to model the \fdiciotto production under different possible configurations of laser-driven accelerators, proton bunches' collection and microfluidic chip designs.
The code was benchmarked against the experimental results, and  
numerical simulations were then used to optimize the setup toward the production of quantities of real medical interest using next generation high rep rate lasers.

\subsection*{Results}
Production of $^{18}$F batches with activities of tens of MBq, which can match the requirements of next generation total body PET scanners, is foreseen to be feasible with $100\,\mathrm{Hz}$ rep rate ultrashort, J-class lasers, and custom designed microfluidic chips. 
This class of lasers have been being developed over the past few years and are going to be commercially available soon.

\subsection*{Conclusion}
We lay down the case for using laser-driven proton accelerators and microfluidic chips to obtain small batches of $^{18}$F radiopharmaceuticals. This can offer the route to the widespread production of personalized, on-demand doses of radiopharmaceuticals, representing a shift in the current centralized paradigm and reducing costs and logistical burdens.

\end{abstract}

\begin{document}

\maketitle
%
%
\thispagestyle{empty}

\section*{Introduction}
Positron Emission Tomography (PET) \cite{Nutt2002} represents one of the most powerful medical imaging modalities, providing functional information on several diseases with unpaired sensitivity, specificity and depth of penetration.
As it is known, it is based on the administration of suitable drugs, involved in some body physiological process, labeled with a positron emitting radioisotope\cite{Conti2016} so as to form a radiopharmaceutical.
Each decay event of the radionuclide then results, after the positron undergoes a close-by positron-electron annihilation, in the emission of two counterpropagating $511\,\mathrm{keV}$ photons.
These are eventually detected by the imaging system surrounding the patient, allowing for a 3D image reconstruction by a so-called PET scanner.
As such, PET imaging strongly relies on the availability of positron emitting radiopharmaceuticals.
Short-lived radioisotopes are usually preferred, to avoid unnecessary exposure of the patient to ionizing radiation.\par

As of today, among the most common radionuclides we can mention   $^{68}$Ga, $^{11}$C and $^{18}$F, with a half life of $68$, $20.4$ and $109.77$ minutes respectively\cite{Martiniova2016, Conti2016, Cole2014}. 
Among these, $^{18}$F is by far the most used one. 
Its manufacturing process is typically initiated using cyclotron-produced proton beams irradiating $^{18}\mathrm{O}$-enriched water so as to produce $[^{18}\mathrm{F}]$fluoride via the $^{18}\mathrm{O}(p,n)^{18}\mathrm{F}$ reaction channel.
After that, due to the short half-life and the peculiarities of the pharmaceutical process, the current production and distribution paradigm of \fdiciotto-based  radiopharmaceuticals entails feeding a  hundreds GBq amount of starting [$^{18}$F]fluoride into an automated synthesizer hosted in heavily shielded hot cells, producing multi-dose  batches of the desired radiotracer, and distributing such batches to distant users (i.e. hospitals). 
This process has many downsides, as the quantity of the radioactive product ultimately used represents a small amount of the starting activity, mainly due to chemical process yields and shipping times. 
For this reason, any traditional producer tends to start from the maximum quantity of radioactivity (of the order of hundreds of GBq) compatible with the cyclotron-based production, by irradiating targets containing $1-2\,\mathrm{mL}$ of [$^{18}$O]H$_2$O with 50-100 $\mu$A of $\sim13\mathrm{MeV}$ protons for a time comparable to the half-life; this allows, after radiopharmaceutical synthesis, 
up to a few tens of batches, each hosting up  to $\sim\!10$ 100-200 MBq doses, to be obtained, and then securely delivered to the final user.  
Such a “centralized” paradigm makes it possible only for “generalistic” radiopharmaceuticals to be economically viable, and therefore available for PET imaging.
As of today, indeed, only [$^{18}$F]FDG, an analogue of glucose,  has seen the development of a widespread production and distribution chain; it is indeed commonly used in PET imaging due to the ubiquitous role of glucose (i.e. energy metabolism) in many diseases.
In this scenario, the development and/or usage of novel, possibly very specific radiotracers that could give patient-personalized information on different diseases (for instance, Alzheimer, infections, non FDG-avid cancer types), is strongly hindered  by operational and cost viability issues, thus limitng the potential impact of PET diagnostics.
For this reason, researchers are now investigating the possibility of “decentralized” paradigms, based, for instance, on mini-cyclotrons \cite{Watts2012}, possibly coupled to the usage of  microchemical systems (i.e. microfluidics)\cite{Pimprikar2025, Pascali2016, Keng2015}, to enable the full production process to happen at peripheral sites with decreased running costs and increased product flexibility. 
With this respect, the recent introduction of Total Body PET scanners \cite{Lan2021}, that drastically increases detection sensitivity up to 40 times, is bound to further decrease the quantity of radioactive product needed for a successful imaging, therefore facilitating such localized mini-batch productions.

\par
In this evolving scenario, laser-driven accelerators  can offer an appealing alternative to cyclotron devices as proton sources.
Acceleration of proton beams via short pulse lasers is a relatively recent research field, deeply intertwined with  the development of high power lasers; as a matter of fact, the first interesting results in this field were achieved and  reported in the literature at the beginning of this century.
The  physical process underpinning laser-driven proton acceleration  is, in the vast majority of experiments, the so-called 
Target Normal Sheath Acceleration (TNSA) \cite{Macchi2013, Daido2012};
it offers a well established, reliable route to the acceleration of beams up to an energy as high as several tens of MeV.
In short, TNSA is initiated by focusing a short ($\lesssim \,\mathrm{ps}$ duration), high power laser pulse at a relativistic intensity ($\gtrsim 10^{18}\,\mathrm{W/cm^2}$) onto a $\sim\!0.1\!-\!10\,\mathrm{\mu m}$ thick solid target, from which a so-called overdense plasma is rapidly created.
The further coupling of laser pulse energy with the plasma leads to a fraction
 of plasma electrons (so-called hot-electrons)  being accelerated up to $\sim \!\mathrm{MeV}$ energy and travelling inside the target, eventually reaching the rear side and leaving it. 
 As a consequence, a huge electric field is established, with typical values reaching the $\mathrm{TV/m}$ value and above.
 Given such field values, unparalleled in conventional accelerators, it is clear that acceleration of  proton bunches with energy up to tens of MeV can occur over a tiny distance\cite{Daido2012, Macchi2013}.
 It can be safely claimed that the size of the "accelerator stage" in a laser-driven proton accelerator (LDPA from now on), once the size of the laser beam focusing optics is included, is of the order of few tens of centimeters, whence the term "table-top accelerators"; in fact, most of the footprint of a laser-driven accelerator is taken by the driving laser system.
Therefore, laser-driven proton accelerators
nowadays offer a viable option as compact and reliable  machines for practical applications, spanning from material characterization\cite{eblpixe2024, Schwenke2004, Mirani2021} to medicine\cite{Kroll2022}. 
In practice, laser-driven proton accelerators used for application are often equipped with compact magnetic beamlines for the transport of the accelerated particles from the source to the target \cite{Brandi2021,Russo2017}.\par 

Radioisotope production from laser-driven proton sources have been investigated since the early 2000s (see for instance { }\cite{Sun2021} and Refs. therein). 
The production of $^{62,64}$Cu\cite{Ledingham2000}, $^{11}$C\cite{Ledingham2000}, $^{13}$N\cite{Santala2000} and [$^{18}$F]FDG\cite{Ledingham2004} was demonstrated in a series of proof-of-concept experiments carried out at the Rutherford Appleton Laboratory in UK.
To the author knowledge, the experiment discussed in Ref. \cite{Ledingham2004}  represents the only one reporting on the translation from the radioisotope production to the radiopharmaceutical synthesis. 
In that case, the number of accelerated protons per shot was $\sim$ 10$^{12}$, with a spectrum cutoff of $\sim\!40\mathrm{MeV}$; 
the peak activity obtained after a single shot irradiation was $\sim 100$ kBq \cite{Ledingham2004}. 
For these pioneeristic experiments, the VULCAN laser system was used, and the energy delivered on target ranged between $200$ and $300\ \mathrm{J}$ (with typical pulse duration of $750$ fs). 
More recently, extensive numerical simulations were reported in
Ref. \cite{Amato2016}, aimed at investigating the feasibility of using the large scale PW laser system at that time under commissioning at the ELI Beamlines facility in Prague to produce quantities of radioisotopes of interest for real medical use.
Although the size of the laser system considered there doesn't make it suitable for distributed production, the possibility of achieving a repetition rate of 10 Hz in the future was considered, and the possible use of microfluidic chips as target was also mentioned.
\par

The large scale laser systems used (or considered in numerical studies) in the above papers are actually hardly scalable for on-site production and are not designed to work at high repetition rate.
In contrast, ultrashort laser systems, with pulse duration in the range of a few tens of fs and peak power of $\sim\!50-100\,\mathrm{TW}$  offer an ideal platform to drive compact proton accelerators, with a footprint compatible with hospital environment, and with concrete perspectives for repetition rates of interest for radioisotopes production. 
Recently, the production of $^{11}$C with a peak activity of $5.2$ kBq was demonstrated using a  table-top laser system delivering $2.5$ J in 25 fs\cite{Tayyab2019}. 
Even though still working in single-shot operation, this work demonstrated the feasibility of using table-top laser systems for this purpose. 
A more recent work\cite{Penas2024} investigated the production of $^{11}$C irradiating a $^{11}$B solid target by means of a laser-driven proton source operating at $0.1\,\mathrm{Hz}$. 
The measured activity was $\sim 233.8 \,\mathrm{kBq}$, and scaling the obtained results to higher repetition rates the authors foresee an activity of $\simeq60 \,\mathrm{MBq}$ for the $10\,\mathrm{Hz}$ case and $\simeq$ 600 MBq for the 100 Hz. 
The main limitation of the majority of these experiments is related to the activation of the solid targets used.  
For instance, for the production of $^{11}$C, the accelerated proton beam is directed onto solid boron \cite{Penas2024, Rodrigues2024} or ammonia borane produced via powder compression\cite{k.l.Batani2025}. As a matter of fact, the production of radiopharmaceutical from this target material is not conventionally adopted, as it would require the extraction of the radioisotope from the solid matrix in a chemical form utilizable for successive radiopharmaceutical production (e.g. [$^{11}$C] Mel). 
In fact, such additional production steps, which act to reduce the amount of available activity in the final pharmaceutical,  have not been reported in LPA-driven experiment so far.\par

The progresses in laser technology, indeed, made possible to have laser systems delivering few joules in tens of fs, at repetition rate as high as 100 Hz \cite{Clady2018, Lera2019}. Such High Repetition Rate (HRR) laser systems are commercially available and are suitable to be employed as laser sources to trigger proton acceleration at the energy of interest for radiopharmaceutical production.
As it is well known,  the cross section for the $^{18}$O(p, n)$^{18}$F nuclear reaction exhibits a  peak at $\simeq 6.5$ MeV \cite{Hess2001}.
LDPAs relying on the TNSA mechanism typically feature a relatively broad spectrum, with a characteristic cut-off energy depending on the laser intensity (and, ultimately, on the available laser energy). 
LDPAs delivering beams with $\sim 10\,\mathrm{MeV}$ cut-off energy, thus enabling $^{18}$F production yield of interest when run at a sufficient repetition rate, as will be discussed in the following, can be engineered to  develop compact radioisotopes production stations.

In this paper we discuss the implementation of an on-demand radioisotope production for the synthesis of $^{18}$F radiopharmaceuticals based on the combination of a HRR laser-driven proton sources and the use of microfluidic target chip which can be directly interfaced with the production of the radiopharmaceutical of interest.\\ 

Advantages of compact systems for on-demand production of $^{18}$F are numerous. Firstly, they do not require the conventional cyclotron-based setup, including vault, with shieldings specifically designed to cope with high fluxes of secondary neutron production from (p,n) reaction ($10^8-10^{10}$ n/s in most typical situations). Moreover, the shielding for gamma radiation in the PET radiopharmacy must also take into account the relatively high activity incoming from a normal cyclotron-based $^{18}$F production (>100 GBq typically). Even though such high activity are still required for large batch production of PET radiopharmaceuticals, an on-demand approach like the one proposed in this paper allows single dose preparation with dramatically lower demand in term of infrastructure and shielding. Nonetheless, installation of cyclotrons poses severe limitations in centers with space constraints, and decommissioning of cyclotron facilities is both expensive and risky due to inherent neutron-activation of both walls and mechanical components. All these issues could be almost completely removed with an on-demand approach based on laser-driven single low-dose production of radiopharmaceutical.

\section*{Methods}

\subsection*{Microfluidic target chip: geometry and operation}

\begin{figure}[ht]
\centering
\includegraphics[width=\linewidth]{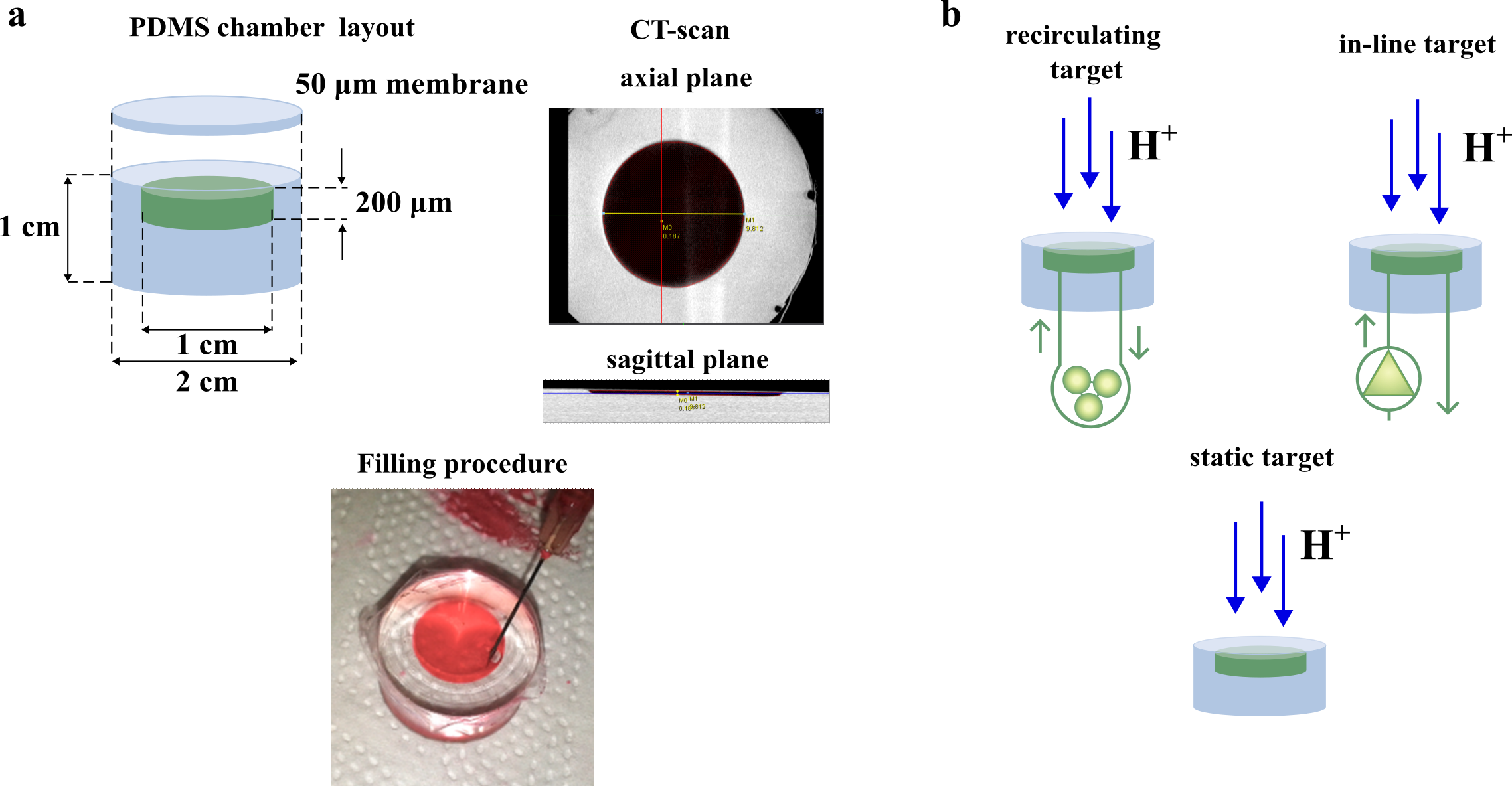}
\caption{a) The microfluidic target chip geometry designed to host $\mu$L enriched water samples in the static target operation mode. On the right-hand side the CT-scan of the microfluidic target chip and the actual chamber during the filling procedure (colored water used to highlight the inner volume). b)  A schematic of the three different operation modalities.}
\label{fig:PDMS}
\end{figure}

The microfluidic target chip consisted of a small polydimethylsiloxane (PDMS) chamber having an external diameter of $2\ $cm, with an internal volume of $15\ \mu$L, closed by a $50\ \mu$m thin PDMS membrane\cite{Zizzari2018}, as shown in Fig.\ref{fig:PDMS}a where a scheme of the microfluidic target chip is reported together with its sagittal and axial Computed Tomography (CT) scan. The inner volume was filled by injecting enriched water through the PDMS membrane using a syringe with needle.\\
A conventional replica molding process was used to fabricate the chamber. The PDMS pre-polymer and the curing agent, mixed in a weight ratio of 10:1, were poured into a metal mold manufactured by mechanical processing. The mixture was cured at $140$°C for $15$ minutes in an oven and then removed from the metal mold. The resulting small chamber had the geometric characteristic and dimensions shown in Figure \ref{fig:PDMS}a. It had a cylindrical shape with an external height of $1$ cm and a diameter of $2$ cm. Inside there was the $200\ \mu$m deep microfluidic chamber, with a diameter of 1 cm and an internal volume of $15\ \mu$L.\\ To close the microchamber, a thin membrane was prepared by spin coating the PDMS prepolymer/curing agent (10:1 weight ratio) on to a glass substrate. The latter was previously cleaned using piranha solution (H$_2$SO$_2$/H$_2$O$_2$ 3:1) and then coated with CLEVIOS PH 500, a water-soluble sacrificial layer. Subsequently, the PDMS mixture was spin coated at 2500 rpm for 20 s to obtain a $50\ \mu$m thick membrane and then cured in an oven at 60 °C overnight. To seal the microchamber with the membrane, a previously reported procedure was followed \cite{Zizzari2019}. Briefly, both the microchamber and the  membrane were treated with oxygen plasma and then placed in conformal contact. The assembled structure was immersed in stirred mQ to dissolve CLEVIOS PH 500, remove the glass substrate and then transfer the membrane to the microchamber.\\

\textcolor{magenta}{
This microfabrication method can be easily adapted to enable three different operation modalities: static, recirculating and in-line target. Each illustrated in Fig.\ref{fig:PDMS}b.
In the recirculating target mode a total volume of 50 $\mu$L is continuously circulated inside the $15\ \mu$L PDMS chamber via an external microfluidic circuit and pump. The in-line target mode foresees a continuous stream of liquid circulating in the $15\ \mu$L PDMS chamber.\\
The static target mode, where the [{$^{18}$O}]H$_2$0 is stationary in the $15\ \mu$L PDMS chamber, is the one chosen for the presented-experiment.
The microfluidic target chip has been also optimized to use the least amount of water, opening the way to simplified radiosynthetic methods, e.g. not involving pre-concentration or azetropic drying \cite{Cvetkovic2012}.}

\subsection*{Montecarlo simulations}

The yield of fluorine-18 isotopes produced irradiating an enriched water sample in the microfluidic chip with a proton beam is estimated by means of Montecarlo simulations \cite{Amin2018,Poignant2016, Infantino2016}. The Geant4-toolkit (G4-v11.2.2 release) was used to develop an application to evaluate the capabilities of a laser-driven proton sources working at 100 Hz to trigger the fluorine-18 production via the $^{18}$O(p,n)$^{18}$F nuclear reaction. The registered physic processes were those provided in the QGSP\_BIC\_HP physic list and the cross section used were those from the experimental dataset G4TENDL1.4.\\
The primary events were generated exploiting the G4GeneralParticleSource class. This allows to easily specify the geometry of the source, the spectral features of the simulated beam and the details of the angular distribution. When needed, the energy and angular distribution  were linked by accessing the event information in the GeneratePrimaries method of the PrimaryGeneratorAction class. For each event the $\theta$ and $\phi$ were assigned according to the proton energy\cite{Mancic2010} redefining the MomentumDirection vector.
The proton beam spectra was registered at the source site and at the entrance of the sample. For each run, which reproduces a single laser shot, the complete list of nuclear reaction is given as output together with the number of produced isotopes, both in fundamental and excited states.\\
The activity of the sample after a single shot irradiation was computed applying the relation $A = \lambda N_{^{18}F}$ being $\lambda = ln(2)/\tau_{1/2}$ the decay constant and $N_{^{18}F}$ the number of produced radioisotopes.\\
To evaluate the overall activity the following relation was used \cite{Lefebvre2006}:
\begin{equation}\label{Activity}
 A_{sum} = A\frac{1-\exp^{-\frac{ln(2)T_i}{\tau_{1/2}}}}{1-\exp^{-\frac{ln(2)}{\nu\tau_{1/2}}}}
\end{equation}
where $\nu$ is the repetition rate and $T_i$ is the irradiation time set equal to the time in which the shots are delivered. 

The characteristics of the delivered proton beam were evaluated according to published scaling laws\cite{Macchi2013, Zimmer2021}. The forthcoming 100 Hz system is expected to deliver 1 J in 25 fs. Assuming $M^2 = 1.5$ and using an F2 optics, the expected intensity is $I_L|_{100Hz} \sim 2.6 \times 10^{20}$ Wcm$^{-2}$ for an $a_0 = 0.85(I_L\lambda_L(\mu\text{m}))^{1/2} = 10.5$ where $I_L$ is expressed in units of $10^{18}$ Wcm$^{-2}$. For these laser parameters a reasonable estimate for the proton beam cutoff energy obtained irradiating $1 \mu$m thick target is $\sim 8$ MeV. The proton spectrum at the source was then set to\cite{PassoniLontano2004}:
\begin{equation} \label{PassoniLontano2004}
    \frac{dN_i}{dE} \propto \frac{1}{T_{e,hot}\sqrt{\exp^{E/T_{e,hot}}-1}}[\Theta(E-E_0)-\Theta(E-E_{cutoff})]
\end{equation}
where the hot electron temperature can be computed according to the relativistic model $T_{e, hot} = m_ec^2(1+2^{1/2}a_0)^{1/2} -1 \sim 1.52$ MeV \cite{Haines2009}.\\
In TNSA, protons are typically emitted within a cone with an half-angle aperture of 15-20° with the most energetic protons located at the target normal\cite{Daido2012}. In the simulation the divergence of the proton beam was set with an half-angle of 15° and the energy distribution was linked to the angular one by the fit function provided by Mancic et al.\cite{Mancic2010}.\\
\textcolor{red}{A first set of simulations was performed including a magnetic beamline to transport the beam for 17 cm and focus it into the area occupied by the sample. The beamline was optimized to transport 8 MeV protons and was constituted by two 40 mm long quadrupoles characterized by a field gradient of $\simeq 100$ T/m\cite{Schillaci2016},  for a total MBL length of 11 cm. The enriched water sample was placed at 5 cm from the last quadrupole.}
\textcolor{red}{The second simulation geometry did not include the magnetic beamline and } to limit the flux decrement over long distances, an auxiliary chamber was designed allowing to place the enriched water sample near to the source point while still being in air. The latter consisted in an hollow cylindrical stainless steel chamber with a $25\ \ \mu$m kapton window at the front. 
The auxiliary chamber was placed at 5 cm from the target, namely the minimum distance granting not running into the diverging laser beam.

\subsection*{Laser-driven proton source for simulation benchmarking}
The experiment was carried out at the ILIL facility\cite{Gizzi2021}. The 220 TW laser system was used to irradiate $5\ \mu$m thick titanium targets to accelerate protons exploiting the TNSA mechanism. The laser amplification chain consists in 4 stages and exploits chirped pulsed amplification technique. After the compressor the laser beam has a temporal duration of $\tau_L = 30$ fs with an energy of $E_L \sim  3 $ J. In the interaction chamber the laser is focused with an F/3 Off axis parabolic mirror in an elliptical focal spot with dimension $\sim (6 \times 11)\ \mu$m containing $\simeq 60 \%$ of the laser energy. The intensity on target is estimated to be $I \simeq 1\times 10^{20}$ Wcm$^{-2}$ with a laser intensity contrast $10^{-7}$ at 50 ps before the main pulse.\\
The proton source was characterized prior to the sample irradiation by means of a Thomson Spectrometer (TS) placed on the target normal and a time of flight (TOF) detector placed at 1.5° from the target nromal.
The average cutoff energy measured over different days of experiments was $E_p = 8.4 \pm  0.2$ MeV with a maximum day to day fluctuation of $10$\%.\par
\begin{figure}[!ht]
\centering
\includegraphics[width=0.55\linewidth]{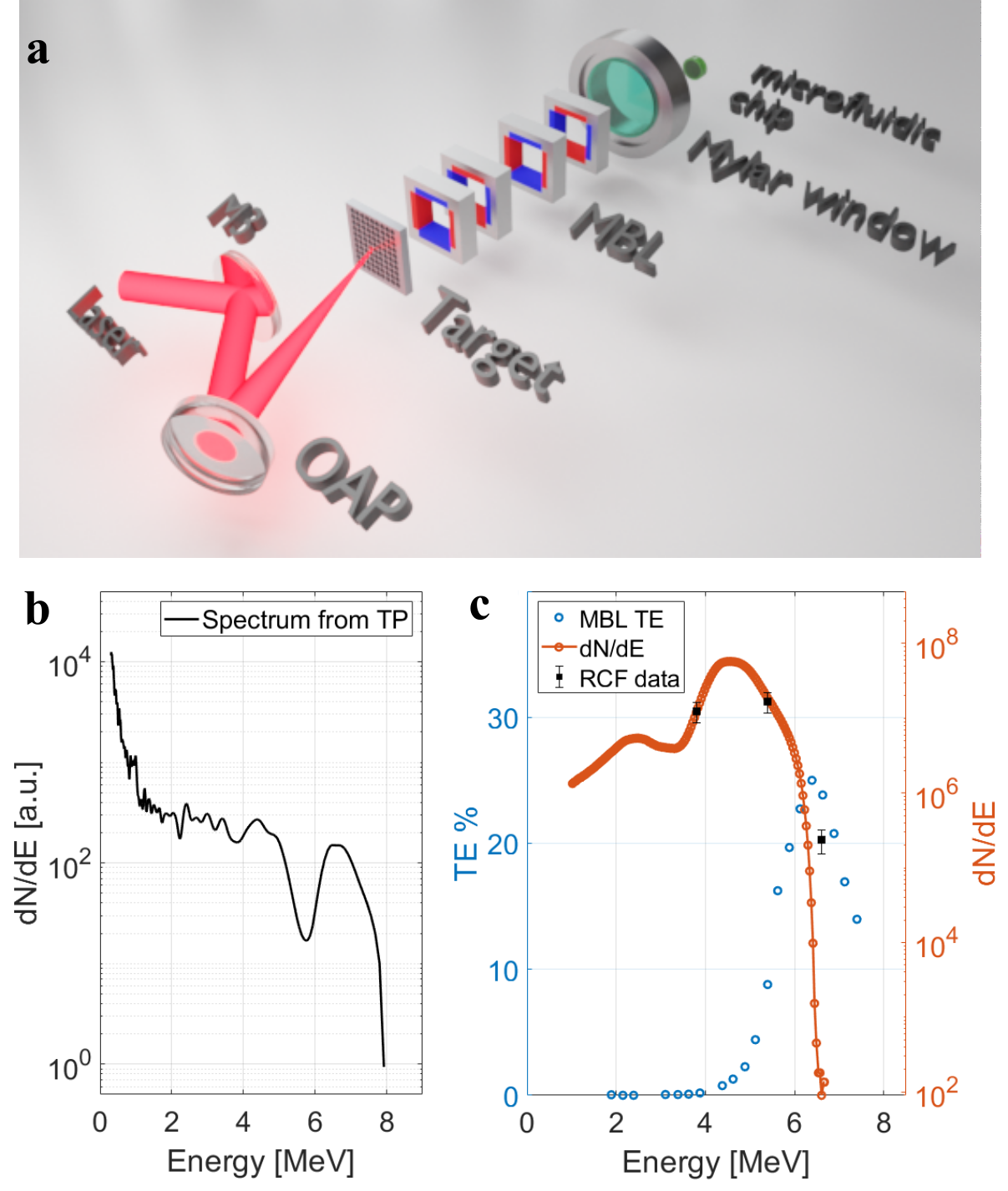}
\caption{a) Scheme of the experimental setup. b) A typical proton spectrum measured by the Thomson Spectrometer. c) The transport efficiency of the magnetic beamline in the configuration optimized to transport 6 MeV protons together with the proton spectrum at the sample as retrived from the Geant4 simulation superimposed to the data collected from the RCF stack.}
\label{fig:ReproducingExperiment}
\end{figure}

In order to transport the proton beam from the interaction point to the sample irradiation station, a magnetic beamline (MBL), constituted by 4 permanent quadrupoles\cite{Russo2017}, was used. The quadrupoles configuration was chosen so to be optimized for the transport of $6$ MeV protons. Downstream the MBL the beam was let in air through a $23\ \mu$m mylar window placed at the vacuum-air interface at 45.3 cm from the laser-plasma interaction point. The window was covered with $13\ \mu$m aluminum foil to prevent photons emitted during the interaction from reaching the sample. The latter consisted in a volume of $15\ \mu$L [$^{18}$O]H$_2$O at 98\% enclosed in the PDMS microfluidic target chip described in the dedicated section and operated in the static target mode.
The setup of the experiment is shown in figure \ref{fig:ReproducingExperiment}a.\\

The proton beam delivered to the sample, placed in air at 15 cm from the mylar window, was characterized by means of a radiochromic film stack placed at the sample position and made from 5 layers of unlaminated EBT3 with the coated side facing the proton beam.\\
The darkening of the first three layers allowed us to asses the presence of particles up to 6.6 MeV and to estimate the number of protons in three different spectral positions, namely $\sim 1.2\times 10^7$ at $3.8$ MeV, $\sim 1.7\times 10^7$ at $5.4$ MeV and $\sim 2.3 \times 10^5$ at $6.6$ MeV with an uncertainty of 30\%.
The enriched water sample irradiation was performed delivering 87 shots in 45 minutes, for a repetition rate of 0.03 Hz. During the first 30 shots a single RCF was placed in front of the sample to asses its correct positioning with respect to the proton beam. The darkened region on the RCF covered a surface of $\sim 190$ mm$^2$ meaning that only the $\sim40\%$ of particles were delivered to the sample.\\

The experimental setup was replicated in the geometry of the Geant4 application. To mimic the effect of the magnetic beamline while sparing computational time, the proton source was designed as a circle with a radius of 6 mm and no divergence. In figure \ref{fig:ReproducingExperiment}c the transport efficiency of the beamline for the different spectral components is given. The proton spectrum after the last quadrupole has been obtained applying the transport efficiency to the typical spectrum measured when the MBL was not in use, shown in figure \ref{fig:ReproducingExperiment}b. Since the MBL was not included in this G4 application the spectrum after the MBL was set as the source spectrum.
The number of primaries was progressively adjusted so to match the expected proton flux at the sample according to the RCF stack measurement as shown in figure \ref{fig:ReproducingExperiment}c. The effect of the RCF during the first shots was taken into account during the simulations.

\subsection*{Activity measurement}
The activity measurement of irradiated $^{18}$O-enriched water was performed with a HPGe gamma spectrometer (Ametek, Ortec). The entire target chamber was read inside a low-background lead shielding;
background subtraction and peak analysis at 511 keV was done with Maestro/Gamma vision (Ameteck, Ortec).

\section*{Results}
The developed Geant4 application was validated by the outcome of dedicated experiments. The current capabilities of the laser-driven proton source available at ILIL were replicated in the simulation geometry and source characteristics, as detailed in the methods section. The activity measured after the enriched water sample irradiation was $5 \pm 0.6$ Bq.\\  The Geant4 application estimated a peak activity $A_{sum} = 5.9 $ Bq. Taking into account the time elapsed from the end of the irradiation to the activity measurement, i.e. $t_m \sim 60$ minutes, the expected activity reduces to $A(t_m) = A_{sum}\exp^{-\lambda t_m} = 5.1$ Bq, in very good agreement with the experiment.\\

\begin{figure}[ht]
\centering
\includegraphics[width=\linewidth]{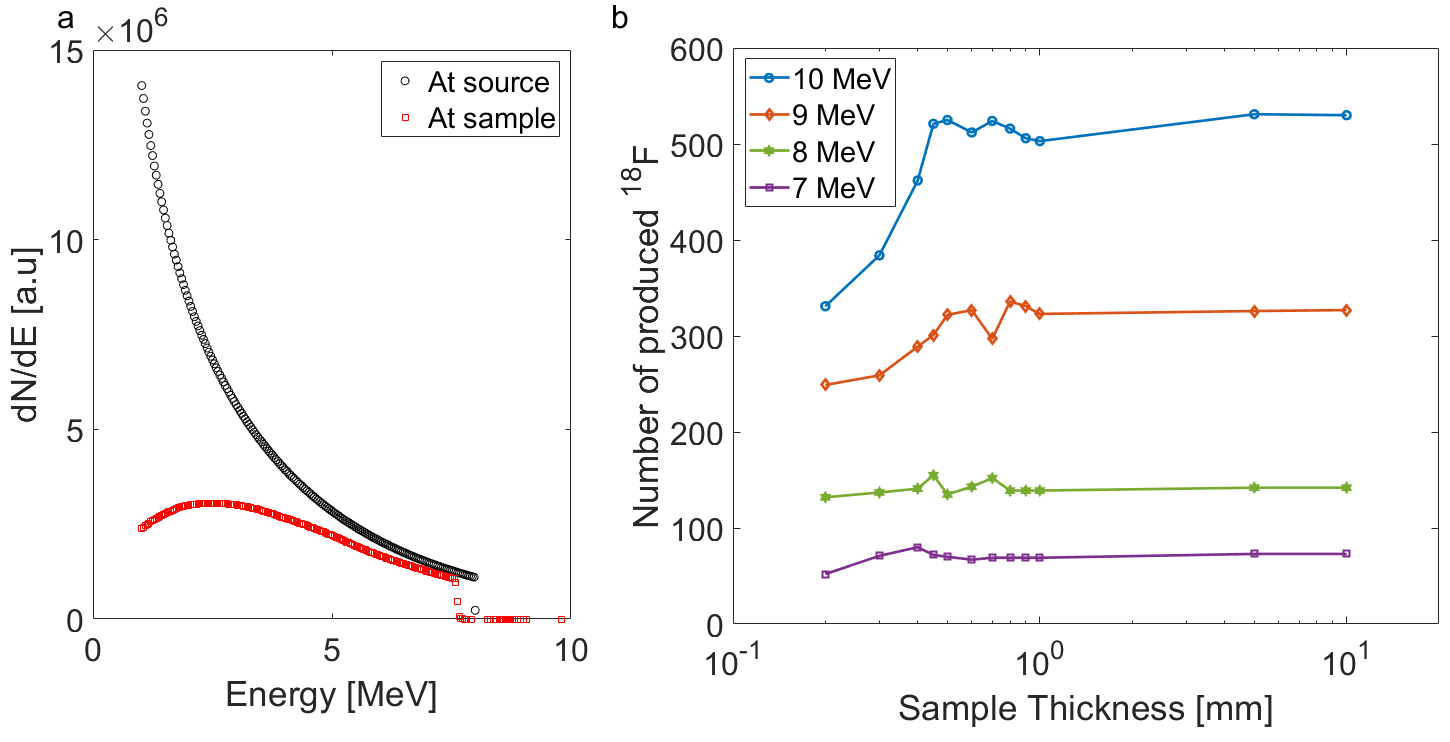}
\caption{a) The proton spectrum as generated at the source compared to the one on sample. The spectrum at source had a cutoff of 8 MeV that is reduced to 7.6 MeV at sample. b) The amount of produced $^{18}$F atoms for different cutoff energies as a function of the sample thickness after a single shot irradiation.}
\label{fig:optmumsample}
\end{figure}

The application was then used to simulate the capabilities of the 100 Hz beamline updating both the source and the geometry as detailed in the methods section.
In figure \ref{fig:optmumsample}a the proton spectra as generated at the source and when reaching the sample are given. A first set of simulation with a small number of primaries ($10^8$) was performed to optimize the sample geometry. The PDMS microfluidic target chip was modified by reducing the front window thickness from $50$ to $25\ \mu$m to minimize the proton energy loss. Different enriched water sample thicknesses were then tested. As shown in figure \ref{fig:optmumsample}b the optimal thickness of the sample varies with the cutoff energy. Taking as reference the 8 MeV cutoff case, the optimal sample thickness is $0.7$ mm corresponding to an enriched water volume of $\sim 55\ \mu$L.\\

\textcolor{red}{These optimized parameters where used to model the sample geometry and evaluate the activities achievable irradiating the sample by guiding the proton beam with the 2 quadrupoles beamline}
According to published experimental results\cite{Vallieres2020, Daido2012, Streeter2025, Sun2021} and numerical evaluation\cite{PassoniTikhonchuk2004, Pukhov2001}, the total number of accelerated protons was estimated to be in the range of $10^{11}$-$10^{12}$. Simulations were performed varying the primaries from $10^{7}$ up to $10^{9}$, the number of produced $^{18}$F for higher fluxes was then retrieved through linear regression.\\
Equation \eqref{Activity} was applied to compute the peak activity after an irradiation time equal to $\tau_{1/2}$. \textcolor{red}{It resulted in 1.2 MBq for $10^{11}$ and 12 MBq for $10^{12}$. The same simulation procedure was used also for the geometry with the sample placed near to the TNSA interaction point, avoiding the employment of the magnetic beamline an activity of 8.1 MBq for $10^{11}$ protons and 81 MBq for $10^{12}$ was reached.}

\section*{Discussion}
\subsection*{Sample activation capabilities} In traditional PET scanners, an optimal single-dose radiopharmaceutical system should be able to produce maximum 200 MBq of final product with an activity yield of 50 \%, therefore requiring a starting amount of 400 MBq of [$^{18}$F]fluoride in water. These values are far beyond the one foreseen by the presented Montecarlo simulations even in the 100 Hz case scenario. However, these requirements are sensibly decreased when considering the new Total Body PET systems. The latter potentially bringing the needed quantity of starting [$^{18}$F]fluoride down to 10-15 MBq, to obtain patient dose of 5-7 MBq \cite{Sun2024, Badawi2019,Hu2022, Cherry2018}. These new systems combined with the utilization of high yielding microfluidic techniques, that allows to achieve an activity yield of the order  of 75 \%,  is bound to further decrease the requirement for starting radioactivity below 10 MBq \cite{Cherry2018}. These activity values are well within the capabilities of the investigated 100 Hz laser-driven source combined with the described microfluidic target chip. Moreover
in our estimates we considered an irradiation time equal to the half-life of the $^{18}$F since, after this irradiation time, the production of new isotopes and their decay starts to balance, reducing the activity increment rate. Nevertheless it is possible to further increase the sample activity by extending this period of time relaxing the requirements on proton fluxes. For instance an irradiation of 12 hours would bring the activity from 8.1 MBq, foreseen with $10^{11}$ proton flux, to $\sim$53 MBq, resulting in a patient delivered dose of $\sim 33$ MBq. Another viable solution to enhance the sample activity is to increase the proton spectra cutoff energy by properly designing the target structure. This would promptly increase the number of produced $^{18}$F, as it is possible to infer from Figure \ref{fig:optmumsample}b. In the frame of on-demand dose production, this second option is the preferable one, since it does not lengthen the radiopharmaceutical production time.

\subsection*{Radiotracers production}
\subsubsection*{Dose on demand approach}
\begin{figure}[!ht]
\centering
\includegraphics[width=0.8\linewidth]{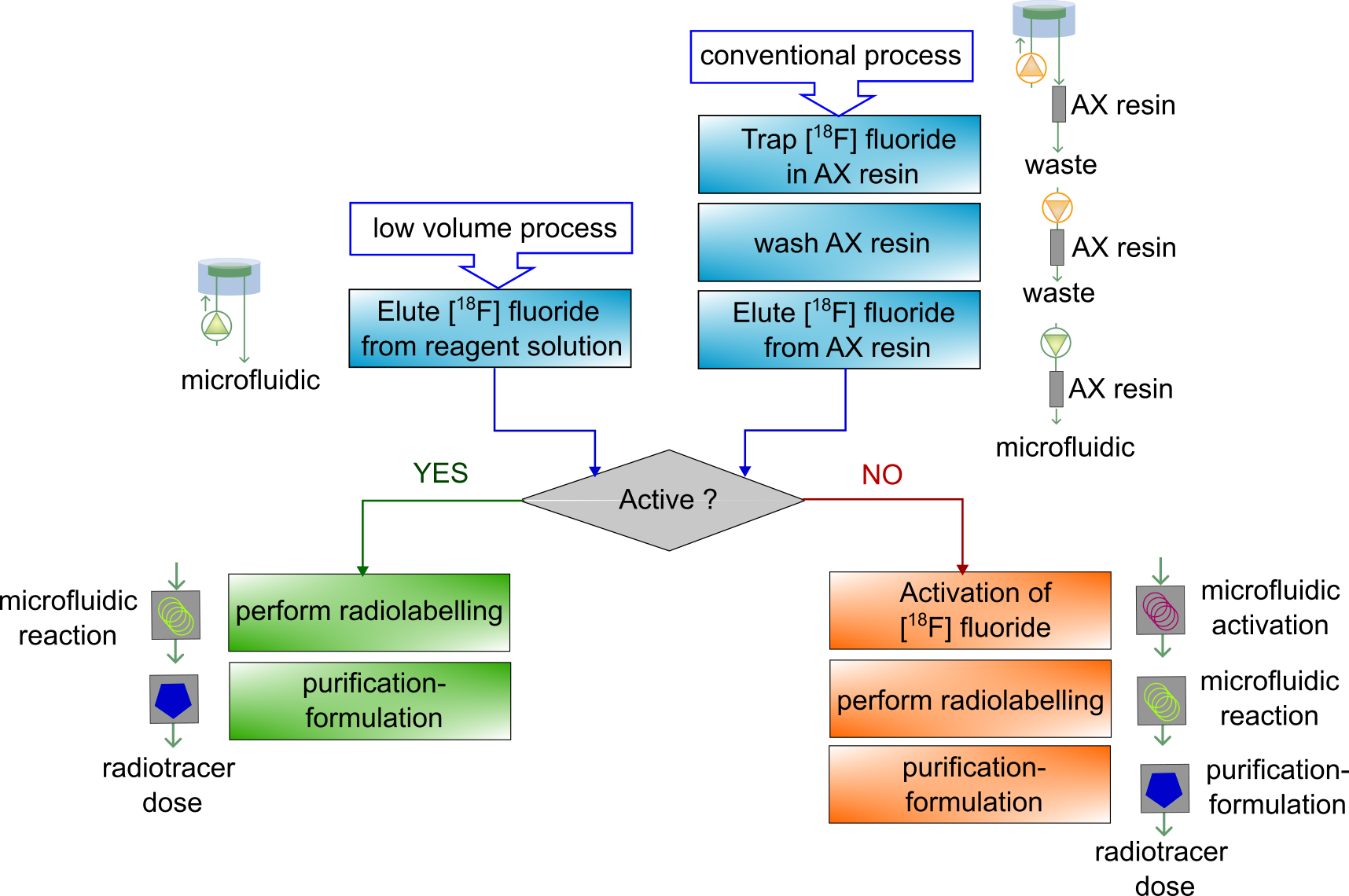}
\caption{Synoptic view  of radiosynthetic process, differentiating the conventional method and the approach achievable with low volumes of acqueos [$^{18}$F]fluoride.}

\label{fig:radiosyntesis}
\end{figure}

Generally, the first step in the $^{18}$F chemistry is the trapping of [$^{18}$F] fluoride into a small bed of anion exchange resin, followed by a washing step with a suitable solvent. The trapped radioactivity is then eluted with an appropriate activating solution, and such mixture can be used directly in the radiofluorination reaction or can be transformed into a more active radiolabelling species. The mixture is then submitted to a purification and formulation process, yielding to the final injectable dose. When the volume of the target water used represents less than the 5\% of the total reaction mixture in organic solvent the aforementioned process can be sensibly simplified. The separation and concentration of $^{18}$F is not required for accessing the majority of radiopharmaceuticals\cite{Mallapura2023, Mallapura2024,Ovdiichuk2021}. A synoptic view of the radiosynthetic process is given in figure \ref{fig:radiosyntesis}.\\ 

\subsubsection*{Disease-specific radiotracers}
The approach adopted in this work is specifically oriented to the production of small batches of radiopharmaceuticals enabling the on-site production of  a variety of disease-specific tracers whose procurement is currently hindered by their costs and low availability. As an example of these tracers we mention: Sodium Fluoride ([$^{18}$F]NaF), prostate cancer tracer ([$^{18}$F]PSMA1007) and active form of radiofluorination solution (e.g. Triflyl fluoride \cite{Pees2018}. Ethenesulfonyl fluoride \cite{Zhang2019}).\\
Sodium Fluoride is a PET tracer used for bone imaging, with applications in cancer metastases diagnosis \cite{Kulshrestha2016}. The production of such tracer represents the simplest application of our system, given the ease and high yields of the process. In this case the [$^{18}$F]fluoride trapped in the AX resin is simply eluted out using an isotonic saline solution and passed through a sterilizing filter, quantitatively yielding to an injectable solution of [$^{18}$F]NaF.\\ 
The generation of active radiofluorination solution is traditionally performed by mean of azetropic distillation. The bulk water is evaporated away and the residual fluoride is reconstituted in organic solvent by addition of a proper countercation and phase-transfer agent. However, applying this process to small amounts of material poses the considerable risk of losing radioactivity within the apparatus. Even if a miniaturized version of this process has been reported \cite{Chao2018} , it is possible to use routes involving radiofluoride relay species, such as sulfonyl fluorides. Following recently published concepts \cite{Pees2018, Zhang2019}, the AX resin can be eluted with a base solution and reacted in a microfluidic serpentine reactor with the appropriate sulfonate precursor, thus generating in situ gaseous sulfonyl [$^{18}$F]fluoride. This radiofluoride relay species can be separated using reported methods for microfluidic distillation \cite{Zizzari2019}, and this gaseous stream represents an active radiofluorination intermediate, that can be directly contacted with a microfluidic stream of the radiopharmaceuical precursor, thus realizing a seamless radiolabelling process. \cite{Cvetkovic2012}\\
The [$^{18}$F]PSMA1007 is an imaging tracer with high specifity for prostate cancer. Its production could be realized in a microfluidic system where the gaseous stream of sulfonyl [$^{18}$F]fluoride species is merged in with a liquid stream of Et$_4$NHCO$_3$ and commercially available precursor, generating a controlled gas-liquid slug flow regime that is directed into a heated serpentine microreactor. Following a recently published method \cite{Cardinale2017} the product is trapped into a set of purification cartridges and impurities are washed away using two solvent mixtures. In a following step, pure [$^{18}$F]PSMA1007 is released in a injectable form by appropiate elution mixture and sterile filtration.\\ 

\subsubsection*{Microfluidic target chip direct interfacing with radiochemistry processes}
The developed microfluidic system has been designed to allow for a direct extraction of the activated enriched water sample to be then treated in the radiochemical processes \cite{Pascali2011, Matesic2017} presenting the advantage of working with low volumes.  From an engineering point of view, the three different target chips can be easily interconnected to both conventional and low-volume apparatuses, independently from the operating modes and the quality of the produced [$^{18}$F]fluoride (active or inactive species in radiochemical reactions), but adopting different interfacing approaches for the static and recirculating/flow strategies. However, the best results in terms of system efficiencies, are achieved by interfacing the target chips with flow microfluidic based modules, such as micromixers or microcolumns, see figure \ref{fig:radiosyntesis}, given the need to handle microliter volumes of reagents. In our specific case, the free-standing PDMS chip produced by soft lithography/replica molding can be easily interconnected via appropriate tubes/connections to the inlet of flow microfluidic radiosynthetic systems. On the other hand, thanks to the advances in the fabrication of microreactors using 3D printing-based techniques\cite{Pascali2025}, it is possible to envisage the production of customized radiosynthetic devices integrating the target chip. We have already produced (but tested in this) 3D-printed targets with internal volume and window thickness similar to those fabricated in PDMS, using resins and instrumentations reported in Cesaria et al.\cite{Cesaria2022} This novel and more versatile approach will be the subject of future studies.\\

In conclusion, in this paper we demonstrated, through simulations benchmarked with experiments, that the combination of microfluidic systems with  HRR laser-driven proton sources can be proficiently used for the on-site production of the radio tracers in mini-batches. The approach proposed here, delivering dose-on demand of the radiopharmaceuticals of interest, represents a step forward in achieving personalized medicine, tailoring the radiotracers on the patient needs for focused diagnostics.

\bibliography{BiblioRadioisotopeProduction}

\section*{Acknowledgements}

The authors acknowledge the following funding sources: Regione Toscana (POR FSE 2014-2020) and VCS srl company (Parma, Italy) with the grant “LaserPIXE” within the research program ARCO-CNR; CNR-funded Italian research network ELI-Italy (D.M. No.631 08.08.2016); JRA ENI-CNR on Fusion Energy (CUP B34I19003070007, CNR DFM.AD006.155); EU Horizon 2020 Research and Innovation Program EuPRAXIA Preparatory Phase, under Grant Agreement No. 101079773; and IFAST, under Grant Agreement No. 101004730. This research has been co-funded by the European Union NextGeneration EU “Integrated Infrastructure Initiative in Photonic and Quantum Sciences”, I-PHOQS (IR0000016, ID D2B8D520, and CUP B53C22001750006), and “EuPRAXIA Advanced Photon Sources”, EuAPS (IR0000030 and CUP I93C21000160006). We would like to thank Mr. D. Mangiullo, technician of CNR-NANOTEC, for providing the metal mold manufactured by mechanical processing.

\section*{Data Availability}
The main data that support the findings of this study are available within the paper. Source data are available from the corresponding authors upon reasonable request.

\section*{Competing interests}
The authors declare no competing interests.\\

\end{document}